\documentclass[lettersize,journal]{IEEEtran}
\usepackage{amsmath,amsfonts}
\usepackage{algorithmic}
\usepackage{algorithm}
\usepackage{array}
\usepackage[caption=false,font=normalsize,labelfont=sf,textfont=sf]{subfig}
\usepackage{textcomp}
\usepackage{stfloats}
\usepackage{url}
\usepackage{verbatim}
\usepackage{graphicx}
\usepackage{cite}
\usepackage{enumitem}
\usepackage[hidelinks]{hyperref}
\usepackage{booktabs}
\usepackage{tabularx}
\usepackage{array}
\usepackage{makecell}
\usepackage[utf8]{inputenc}
\DeclareUnicodeCharacter{2011}{-}
\begin{document}

\title{DLAMP: Dual-Length Transformer-VAE and Latent Diffusion for Multi-Objective Antimicrobial Peptide Design}
\author{Anshul Chaudhary, Abhishek Verma, and Ritesh Maurya\\[-0.2em]
{\small Department of Computer Science and Engineering, Madan Mohan Malaviya University of Technology, Gorakhpur, India}\\[-0.2em]}
\maketitle
\begin{abstract}
Antimicrobial peptide design requires balancing goals such as activity, potency, toxicity‑related properties and sequence diversity. Earlier computational work looked at methods like autoencoders, protein language models, diffusion‑based generation and property‑guided peptide optimization. This work combines those ideas in a framework that uses generation branches for different peptide lengths and ranks the resulting candidates according to several predicted properties. Peptides of 5–40 amino acids and 41–60 amino acids are handled separately. Candidate evaluation considers predicted activity, pMIC, hemolysis, sequence novelty and physicochemical properties. Selection is based on Pareto‑based optimization, with an added rule that predicted hemolysis must not worsen compared to a defined baseline. This rule gives a way to pick candidates while balancing competing objectives. The antimicrobial peptide framework was tested through reconstruction analysis, comparisons with candidate populations, objective-space analysis, sequence novelty assessment and model-associated attribution. Across the two length groups the final population contained 1,000 computationally generated antimicrobial peptide candidates. Statistical analysis found differences in some antimicrobial peptide comparisons but the effect sizes were negligible. These results do not support a claim of improvement across all evaluated objectives. All biological properties reported were predicted computationally not measured. The antimicrobial peptide sequences should therefore be treated as candidates for investigation with independent-seed evaluation and experimental validation needed to confirm whether the antimicrobial peptide framework produces reliable improvements in antimicrobial activity, potency and safety-related properties.
\end{abstract}


\section{Introduction}
\IEEEPARstart{A}{ntimicrobial} peptides (AMPs) are an important class of bioactive molecules involved in the defense of organisms against microbial pathogens. Their broad range of antimicrobial activities, together with their diverse sequence and structural characteristics, has motivated their investigation as potential alternatives or complements to conventional antibiotics. Many AMPs interact with microbial membranes through a combination of electrostatic and hydrophobic interactions, although other mechanisms, including intracellular targeting, have also been reported. These properties make AMPs attractive candidates for therapeutic development, but they also create challenges in understanding and controlling their biological activity\cite{savitskaya2023exploring, chen2023antimicrobial}.

Despite their promise, the development of AMPs is constrained by several interconnected factors. Antimicrobial potency alone is insufficient to establish therapeutic suitability; peptide stability, selectivity, toxicity, and manufacturability must also be considered. In particular, the physicochemical properties that contribute to antimicrobial activity can overlap with those associated with damage to mammalian cell membranes. Hemolysis is therefore an important liability to assess during peptide design, rather than a secondary property to consider only after candidates have been generated\cite{chen2023antimicrobial, plisson2020machine}.

Computational methods provide a practical way to explore peptide sequence space before committing resources to synthesis and experimental screening. Machine learning models have been used to identify potential AMPs from biological sequence collections, while deep learning approaches have extended this capability toward the generation of previously unobserved candidates. For example, Ma et al. combined neural language-model architectures to identify candidate AMPs from the human gut microbiome and experimentally investigated a subset of the predicted sequences\cite{ma2022identification}. Such studies demonstrate the potential of computational approaches to prioritize candidates for further investigation. However, computational predictions remain a screening mechanism: a sequence classified as antimicrobial by a model is not necessarily biologically active under experimental conditions.

\subsection{Generative modeling for antimicrobial peptide design}
The emergence of deep generative models has expanded computational peptide design beyond the identification of sequences already present in biological databases. Variational autoencoders (VAEs) learn a continuous latent representation from which sequences can be reconstructed or sampled, while diffusion models learn to generate data through a progressive denoising process\cite{ho2020denoising, kingma2013auto}. These approaches offer different ways to represent and explore complex sequence distributions, making them relevant to the generation of peptide candidates with desired characteristics. 

Protein language models provide another important development in this area. Models such as ESM-2 learn representations from large collections of protein sequences and capture statistical relationships that can be useful for downstream protein analysis and design\cite{lin2023evolutionary}. Their representations have consequently been explored as a basis for computational peptide generation. Nevertheless, the choice of representation and generative architecture remains consequential: a model must preserve sequence-level validity while providing a useful space in which candidate properties can be explored.

Recent work has demonstrated the feasibility of diffusion-based AMP generation. AMP-Diffusion uses protein language model representations and latent diffusion to generate candidate peptides, followed by computational screening and experimental evaluation of selected sequences\cite{torres2025generative}. AMPGen uses an evolutionary information-guided diffusion approach and combines generation with activity prediction and physicochemical screening\cite{jin2025ampgen}. More recently, NHAMP introduced multi-guided latent diffusion for computational generation under antimicrobial and hemolysis-related conditions\cite{qin2026controllable}. These studies establish that diffusion-based peptide design is an active and rapidly developing research direction. They also show that generative quality, predicted activity, and safety-related properties must be evaluated together rather than treated as interchangeable outcomes.

\subsection{Research gap and motivation}
Recent generative AMP studies have demonstrated that latent representations, diffusion-based generation, and property-guided optimization can be used to explore peptide sequence space\cite{torres2025generative,jin2025ampgen,qin2026controllable, wang2025artificial}. However, these methods differ in how they link sequence generation, property prediction and candidate selection. If we train one model on peptides that vary a lot in length it becomes harder to understand how the generative model behaves for different length groups. Likewise if we build property guidance into the generation step it is harder to separate the quality of the generated sequences from the rules we use for candidate selection.

This leads us to a paradigm where we decouple sequence generation and candidate selection. The proposed method builds the branches for ranges of peptide lengths. Once the branches have generated sequences, the method assesses each sequence for predicted activity, potency and haemolysis. When the method does candidate prioritisation, it considers all these properties together. Separating the two stages allows the method to clearly see how well each generative branch reconstructs sequences, how the generated populations differ in predicted properties, and how the candidate selection rule changes which candidates stay.

We also treat hemolysis with a rule instead of a separate screening step after generation. For each candidate the selection step compares predicted hemolysis with a value. Then mixes this check with Pareto-based selection, for the other goals. This gives the framework a rule: avoid candidates whose predicted hemolysis rises compared to the baseline while still considering activity and potency. Because the rule uses predicted values it does not prove that the chosen peptides are experimentally safe.

Thus the main contribution of this study is not latent diffusion, not new Transformer-based variational autoencoders, not new protein-language-model representations and not new Pareto optimization on their own. Instead, we test an integrated system that uses length-specialized generation and a baseline-relative multi-objective candidate prioritization, for computational AMP design. We evaluate this framework by looking at how it reconstructs sequences, how it performs when we generate without guidance by comparing statistics of whole populations by analyzing the objective space by checking how novel the sequences are and by attributing the model’s decisions.

\subsection{Contributions}
The main contributions of this study are summarized as follows:
    \begin{enumerate}[label=\arabic*)]
    \item Length-specialized generative design: A dual‑regime computational generation strategy has been developed for peptides (5–40 aa) and, for longer peptides (41–60 aa). This approach lets us model the two different sequence distributions separately instead of combining them into one joint generative space.
    \item Integrated multi-objective candidate prioritisation: The resulting sequences are jointly scored with predicted activity, pMIC and haemolysis. These scores are combined with the novelty of the sequences, in terms of physicochemical properties. This helps create a step to rank the candidates after they are created.
    \item Baseline-hemolysis-aware decision strategy: The candidate selection method is created so that predicted hemolysis remains within a limit defined by the baseline level. Activity and potency still direct a Pareto-based ranking. The candidate selection method prevents hemolysis from worsening beyond the baseline by treating hemolysis as a filter, after generation. The rule that stops hemolysis degradation is incorporated into the candidate selection method.
    \item Comprehensive computational evaluation: The framework is evaluated through reconstruction analysis, unguided generation population‑level statistical testing, objective‑space analysis, novelty assessment and model‑associated attribution. The framework also keeps a split, between predictor‑derived evidence and experimentally established biological properties.
\end{enumerate}
\section{Related Work}
\subsection{Machine Learning and Generative Models for AMP Design}
Machine learning has become a tool, for antimicrobial peptide discovery. Machine learning supports sequence classification, activity prediction and candidate prioritization. Traditional methods rely on designed sequence and physicochemical features. In contrast deep learning approaches can learn complex patterns from antimicrobial peptides sequences\cite{plisson2020machine, ma2022identification}. However, predicting what an existing sequence will do is different, from coming up with sequences. A generative framework has to search through the space of possible sequences. It needs to create sequences that make sense biologically and also have the features we want.

Variational autoencoders (VAEs) provide a continuous latent representation that can be sampled to generate new sequences. Dean and Walper demonstrated the feasibility of VAE-based de novo AMP generation, including experimental evaluation of generated candidates\cite{dean2020variational}. PepVAE further combined generative modeling with activity prediction to support peptide design\cite{dean2021pepvae}. These studies motivate latent-space generation, although reconstruction quality alone does not guarantee antimicrobial activity, low hemolysis, or sequence novelty.

Other generative approaches have explored multi-property design. Multi-CGAN uses conditional generation to produce peptides with multiple desired attributes, illustrating how property requirements can be incorporated into the generation process\cite{yu2024multi}. Such approaches also highlight the challenge of balancing objectives when several predicted properties must be satisfied simultaneously.

\subsection{Protein Language Models and Diffusion-Based Generation}
Protein language models learn sequence representations from large protein corpora . For example, ESM-2 showed the capacity of large-scale protein language models to capture information relevant to protein structure and function\cite{lin2023evolutionary}. These representations can be used to aid downstream prediction and generative modelling, but their utility for AMP design depends on how they are incorporated into the framework.

Recent diffusion-based studies have explored different ways to generate antimicrobial peptides (AMPs). AMP-Diffusion combines protein language model representations with latent diffusion and computational screening\cite{torres2025generative}. AMPGen incorporates evolutionary information into diffusion-based generation and candidate scoring\cite{jin2025ampgen}. ProT-Diff also uses protein language representations and diffusion, with selected candidates evaluated experimentally\cite{wang2024prot}.
\begin{table*}[!t]
\caption{POSITIONING OF THE PROPOSED AMP DESIGN FRAMEWORK RELATIVE TO RECENT GENERATIVE APPROACHES}
\label{tab:amp_framework_comparison}
\centering
\fontsize{7.5}{8.8}\selectfont
\setlength{\tabcolsep}{2.5pt}
\renewcommand{\arraystretch}{1.05}

\begin{tabularx}{\textwidth}{@{}p{1.55cm}
>{\raggedright\arraybackslash}X
>{\raggedright\arraybackslash}X
>{\raggedright\arraybackslash}X
>{\raggedright\arraybackslash}X
>{\raggedright\arraybackslash}X
>{\raggedright\arraybackslash}X@{}}

\toprule

\textbf{Study} &
\textbf{Generation Strategy} &
\textbf{Length Strategy} &
\textbf{Property-Aware Design} &
\textbf{Hemolysis Strategy} &
\textbf{Candidate Decision} &
\textbf{Evaluation/Analysis} \\

\midrule

Dean and Walper (2020) \cite{dean2020variational} &
VAE-based generation &
Single framework &
Activity prediction &
Not central &
Candidate screening &
De novo generation; experimental evaluation \\

PepVAE \cite{dean2021pepvae} &
VAE-based generation &
Dataset-specific &
Activity prediction &
Not central &
Activity-oriented design &
Activity evaluation \\

Multi-CGAN \cite{yu2024multi} &
Conditional GAN &
Dataset-specific &
Multi-property conditioning &
Property-dependent &
Conditional generation &
Multi-property design \\

Diff-AMP (2024) \cite{wang2024diff} &
Diffusion + attention &
General AMP generation &
Multi-attribute prediction and optimization &
Included among predicted attributes &
Iterative attribute optimization &
Generation and attribute analysis \\

ProT-Diff (2024) \cite{wang2024prot} &
Protein LM + diffusion &
Variable lengths &
Activity screening and experimental evaluation &
Experimental hemolysis evaluation &
Computational screening &
Sequence diversity and experimental validation \\

AMPGen (2025) \cite{jin2025ampgen} &
Evolution-conditioned diffusion &
15--35 aa &
Activity discrimination and target-specific MIC &
Physicochemical filtering &
Scoring/filtering &
Diversity and database novelty \\

NHAMP (2026) \cite{qin2026controllable} &
ESM-2-guided latent diffusion &
Single latent-diffusion framework &
Activity and condition-guided generation &
Non-hemolytic guidance during denoising &
Joint efficacy--safety guidance &
Physicochemical and embedding analysis \\

\textbf{This work} &
\textbf{Dual length-specific Transformer-VAE + latent diffusion} &
\textbf{5--40 and 41--60 aa} &
\textbf{Post-generation AMP, pMIC, and hemolysis evaluation} &
\textbf{Baseline-relative predicted-hemolysis non-degradation} &
\textbf{Pareto-based candidate prioritization} &
\textbf{Statistical, novelty, objective-space, and attribution analysis} \\

\bottomrule
\end{tabularx}
\end{table*}
NHAMP takes a different approach by using multi-guided latent diffusion to account for antimicrobial activity and non-hemolytic properties during denoising\cite{qin2026controllable}. These methods differ in how they use predicted properties during peptide design. Some incorporate guidance directly into the generation process, while others evaluate and screen candidates after generation. The present framework follows the latter approach, with an additional separation based on peptide length. Short peptides (5–40 amino acids) and longer peptides (41–60 amino acids) are generated through separate branches and then assessed using a common set of property predictors. Candidate selection combines Pareto-based multi-objective handling with a baseline-relative constraint on predicted hemolysis. This design allows sequence generation and candidate prioritization to be evaluated separately. It also makes it possible to examine whether the selection procedure meets its hemolysis constraint without assuming that the generative models themselves have improved or that the selected peptides are experimentally safer.

\subsection{Multi-Objective and Hemolysis-Aware Candidate Design}
AMP design often has to balance goals, such, as antimicrobial power, strength, precision and safety. Multi-objective optimization lets us keep these balances without turning every goal into one weighted score.

Existing methods incorporate predicted properties at different stages, making consistent property evaluation important across the workflow. Conditional generation can impose desired attributes during sampling while iterative optimization and downstream screening can prioritize candidates after generation\cite{jin2025ampgen, dean2021pepvae, yu2024multi}. NHAMP represents a particularly direct form of property-aware generation by incorporating antimicrobial and non-hemolytic conditions into latent diffusion guidance\cite{qin2026controllable}. 

The present framework adopts a different coupling strategy. Rather than modifying the diffusion process to directly enforce a hemolysis condition, predicted hemolysis is incorporated at the candidate-selection stage through a baseline-relative non-degradation rule combined with Pareto-based prioritization. The distinction is therefore not the use of hemolysis prediction itself, but where and how the predicted property enters the computational decision process. The rule constrains predicted hemolysis relative to a local baseline and should not be interpreted as an experimental safety guarantee.

\subsection{Positioning of the Present Framework}
Existing research establishes the feasibility of VAE-based AMP generation, protein-language-model representations, diffusion-based peptide generation, and property-aware optimization. The comparison in Table~\ref{tab:amp_framework_comparison} shows that these capabilities have been combined in different ways across recent studies. The present framework is positioned around a different organization of the design process: length-specialized generative modeling is separated from downstream multi-objective candidate prioritization, and predicted hemolysis is used through a baseline-relative non-degradation rule during candidate selection.

The distinguishing methodological element of the present framework is therefore not the use of diffusion, protein-language-model representations, hemolysis prediction, or Pareto optimization individually. Instead, it is the formulation of a baseline-relative candidate decision operator that acts after local latent generation and Pareto filtering. For each baseline proposal, the operator retains nondominated candidates whose predicted hemolysis does not exceed that of the corresponding baseline whenever such candidates exist, while preserving the competing activity and potency objectives. This establishes a local non-degradation criterion at the candidate-decision level rather than imposing a global hemolysis threshold or incorporating the property directly into the diffusion denoising process. The dual-length generative branches provide the sequence-space specialization required to apply this decision mechanism separately to substantially different peptide-length regimes.

\section{MATERIALS AND METHODS}
\begin{figure*}[!h]
\centering
\includegraphics[width=1\textwidth]{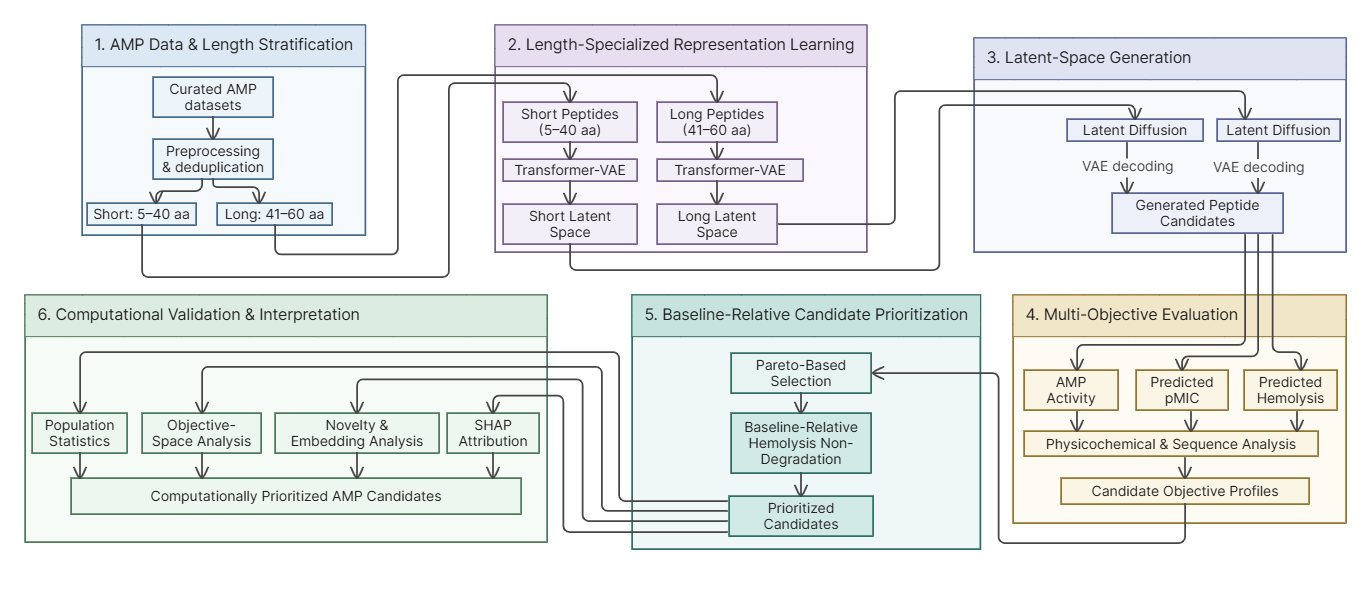}
\caption{Layered architecture of the proposed computational AMP design framework. Length-specific Transformer-VAE branches learn separate sequence representations for short (5–40 aa) and long (41–60 aa) peptides, followed by branch-specific latent generation and decoding. Generated candidates are evaluated using predicted activity, pMIC, hemolysis, and physicochemical properties, and prioritized using Pareto-based selection with a baseline-relative hemolysis non-degradation criterion. The final layer summarizes population-level validation, novelty analysis, and model-associated interpretation.}
\label{fig:framework}
\end{figure*}

The proposed framework divides computational AMP design into two stages: length-based sequence generation and candidate-level multi-objective prioritization. In the first stage, the model learns sequence representations for short peptides (5–40 amino acids) and longer ones (41–60 amino acids), generating candidates within their respective latent spaces. In the second stage, the generated candidates are evaluated using property predictors. A relative hemolysis non-degradation criterion is applied alongside Pareto-based objective handling to prioritize the best candidates. The full architecture is shown in Fig~\ref{fig:framework}. All biological properties used for prioritization are estimates derived from predictors, not experimental data.
\subsection{Dataset Collection and Preprocessing}
AMP sequence records were collected from DBAASP, DRAMP, and AMPBench-MT resources \cite{pirtskhalava2021dbaasp, ma2025dramp, zhou2026ampbench} and processed to construct the project’s master dataset. The preprocessing pipeline included sequence cleaning, duplicate removal, length-based partitioning, and the creation of separate training, validation, and test sets for the generative models.

The framework considers two operational peptide-length regimes: short peptides containing 5–40 amino acids and longer peptides containing 41–60 amino acids. The regimes were defined from the empirical dataset distribution and the objective of learning length-specific generative distributions. The curated dataset contains 15,789 short peptides and 679 long peptides, with the latter representing approximately 4.1\% of the population. A pooled model would therefore be dominated by the short-peptide distribution. Accordingly, length stratification was used as a modeling strategy to preserve regime-specific sequence distributions rather than as a biological definition of AMP classes. The resulting long branch nevertheless remains data-limited, which is considered when interpreting its reconstruction and generation performance. The corresponding VAE architecture and data partitions are summarized in Table ~\ref{tab:data_partitions}.
\begin{table}[!ht]
\caption{DATA PARTITIONS USED FOR TRANSFORMER-VAE TRAINING}
\label{tab:data_partitions}
\centering
\setlength{\tabcolsep}{10pt}
\begin{tabular}{lcccc}
\hline
\textbf{Branch} & \textbf{Training} & \textbf{Validation} & \textbf{Test} & \textbf{Length} \\
\hline
Short & 12,631 & 1,579 & 1,579 & 5-40 \\
Long  & 543    & 68    & 68  & 41-60  \\
\hline
\end{tabular}
\end{table}

The short and long branches were trained separately to preserve the length-specific modeling strategy. The resulting training sets remain substantially imbalanced, with 12,631 short-peptide sequences compared with 543 long-peptide sequences. This data limitation is particularly relevant to the long branch and should be considered when interpreting its reconstruction fidelity, latent-space coverage, and generated-population characteristics. The separate modeling strategy therefore addresses the dominance of the short-peptide distribution in the pooled dataset but does not eliminate the underlying scarcity of long-peptide training examples.

The project uses exact sequence deduplication and separate held-out partitions. However, the VAE split is random rather than explicitly homology-clustered; therefore, the reported reconstruction performance should not be interpreted as a fully homology-independent generalization estimate. The benchmark datasets used for AMP activity, pMIC, and hemolysis prediction were curated separately for their respective prediction tasks.

\subsection{Sequence Encoding}
Each peptide was represented using a 24-token vocabulary comprising the 20 canonical amino acids and four special tokens for padding, sequence boundaries, and masking. 

For an input peptide \(x = (x_1, \ldots, x_L)\), the encoder constructs a token sequence

\[
x = (\mathrm{SOS}, x_1, \ldots, x_L, \mathrm{EOS})
\]
Sequences were represented as SOS–amino-acid tokens–EOS and padded to branch-specific maximum lengths of 42 and 62 positions for the short and long regimes, respectively. Attention masks excluded padding tokens, and the decoder used causal autoregressive attention during reconstruction and generation. This representation models sequence identity and order but does not explicitly encode three-dimensional structure, stereochemistry, membrane environment, or post-translational modifications.

\subsection{Length-Specialized Transformer-VAE Representation Learning}
Separate Transformer-VAE branches were trained for the short and long peptide regimes, with independent model parameters and branch-specific positional capacities. This separation provides two latent spaces tailored to the substantially different sequence distributions represented by the two length regimes. The same general VAE formulation is used in both branches so that downstream candidate evaluation can be performed under a common computational protocol.

Each encoder consists of six Transformer layers \cite{vaswani2017attention} with 256-dimensional embeddings, eight attention heads, a 1024-dimensional feed-forward layer, and 0.1 dropout. The latent dimension is 128.

Let \(h_1, \ldots, h_T\) denote the contextual token representations produced by the encoder.

A masked mean-pooling operation produces a sequence-level representation:
\[
\mathbf{h} =
\frac{\sum_{t=1}^{T} m_t \mathbf{h}_t}
{\sum_{t=1}^{T} m_t}
\]
where \(m_t\) indicates whether position \(t\) corresponds to a valid, non-padding token.

The pooled representation is projected into the latent mean and log-variance:
\[
\boldsymbol{\mu} = W_\mu \mathbf{h} + b_\mu,
\]
\[
\log\boldsymbol{\sigma}^{2}
= W_\sigma\mathbf{h}+b_\sigma.
\]
During training, a latent vector is sampled using the reparameterization trick:
\[
\mathbf{z} = \boldsymbol{\mu} + \boldsymbol{\sigma} \odot \boldsymbol{\epsilon},
\quad \boldsymbol{\epsilon} \sim \mathcal{N}(\mathbf{0}, \mathbf{I}).
\]
The decoder reconstructs the sequence from shifted token inputs and the latent vector. Latent conditioning is implemented through feature-wise linear modulation (FiLM) \cite{perez2018film} in the Transformer decoder blocks:
\[
\operatorname{FiLM}(\mathbf{h},\mathbf{z})
= (1+\boldsymbol{\gamma}(\mathbf{z}))\odot\mathbf{h}
+ \boldsymbol{\beta}(\mathbf{z}).
\]
Here, $\boldsymbol{\gamma}$ and $\boldsymbol{\beta}$ are learned projections of the latent vector. The final decoder layer produces token-level logits over the 24-token vocabulary.

The training objective combines reconstruction loss and KL-divergence regularization:
\[
\mathcal{L}_{\mathrm{VAE}}
= \mathcal{L}_{\mathrm{rec}} + \beta \mathcal{L}_{\mathrm{KL}}.
\]
The reconstruction term is token-level cross-entropy excluding padding tokens. The KL term regularizes the approximate posterior toward a standard normal prior:
\[
\mathcal{L}_{\mathrm{KL}}
= -\frac{1}{2}\sum_j
\left(1+\log\sigma_j^2-\mu_j^2-\sigma_j^2\right).
\]
The effective KL coefficient is increased through a warm-up schedule, reaching a maximum value of 0.02 over 20,000 training steps.
The short model was trained for 150 epochs with a batch size of 64, while the long model was trained for 200 epochs with a batch size of 32. Both used AdamW with a learning rate of \(10^{-4}\), weight decay of \(10^{-2}\), cosine learning-rate scheduling, gradient clipping at 1.0, and seed 42. Mixed-precision training was enabled when supported by the available GPU.

The reconstruction evaluation was performed before latent extraction, and the selected checkpoints were subsequently used to map the training sequences into the 128-dimensional latent spaces used for branch-specific diffusion training.
\begin{table}[!t]
\caption{VAE-ARCHITECTURE, TRAINING CONFIGURATION, AND RECONSTRUCTION PERFORMANCE OF THE TRANSFORMER-VAE BRANCHES}
\label{tab:vae_configuration}
\centering
\fontsize{10}{11.5}\selectfont
\setlength{\tabcolsep}{4pt}
\renewcommand{\arraystretch}{1.15}

\begin{tabular}{@{}lcc@{}}
\toprule
\textbf{Metric} & \textbf{Short (5--40 aa)} & \textbf{Long (41--60 aa)} \\
\midrule
Transformer layers     & 6       & 6       \\
Embedding dimension    & 256     & 256     \\
Attention heads        & 8       & 8       \\
Feed-forward dimension & 1,024   & 1,024   \\
Dropout                & 0.1     & 0.1     \\
Latent dimension       & 128     & 128     \\
Training epochs        & 150     & 200     \\
Batch size             & 64      & 32      \\
Learning rate          & $10^{-4}$ & $10^{-4}$ \\
Weight decay           & $10^{-2}$ & $10^{-2}$ \\
Maximum KL coefficient & 0.02    & 0.02    \\
KL warm-up             & 20,000 steps & 20,000 steps \\
Token accuracy         & \textbf{0.7451} & \textbf{0.5294} \\
Exact sequence match   & \textbf{0.1463} & \textbf{0.0147} \\
Perplexity             & \textbf{2.3529} & \textbf{4.3766} \\
\bottomrule
\end{tabular}
\end{table}
Table \ref{tab:vae_configuration} summarizes the architecture, training configuration, and reconstruction performance of the two length-specific Transformer-VAE branches.

\subsection{Latent-Space Generation}
The trained VAE encoders were used to map sequences into their corresponding 128-dimensional latent spaces. Separate diffusion models were then trained for the short and long branches, preserving the length-specific latent distributions learned during representation learning.

For a clean latent vector \(z_0\), the forward diffusion process progressively introduces Gaussian noise:
\[
q(\mathbf{z}_t \mid \mathbf{z}_0)
= \mathcal{N}\left(
\sqrt{\bar{\alpha}_t}\mathbf{z}_0,
(1-\bar{\alpha}_t)\mathbf{I}
\right).
\]
where \(\bar{\alpha}_t\) is determined by the diffusion noise schedule.

The denoising model learns to estimate the noise added at timestep t. Its training objective is expressed as
\[
\mathcal{L}_{\mathrm{diff}}
= \mathbb{E}_{\mathbf{z}_0,t,\boldsymbol{\epsilon}}
\left[
\left\|
\boldsymbol{\epsilon}
-\boldsymbol{\epsilon}_{\theta}(\mathbf{z}_t,t)
\right\|_2^2
\right].
\]
The short branch uses a 1,000-step DDPM formulation\cite{ho2020denoising}, while the long branch uses a 50-step denoising diffusion implicit model (DDIM) \cite{song2020denoising} inference procedure. Generated latent samples were decoded using the corresponding trained Transformer-VAE decoder to obtain peptide candidates.

This stage is intentionally separated from property-based candidate prioritization: diffusion generates candidates in the learned sequence manifold, whereas downstream predictors and the selection rule determine which candidates are prioritized.

\subsection{Predictor-Based Candidate Evaluation}
Each generated sequence is evaluated using three frozen prediction models and a physicochemical characterization module.
\begin{enumerate}[label=\arabic*)]
\item AMP activity prediction: The AMP activity predictor is an XGBoost classifier trained using 29 sequence-derived features. It produces a predicted activity probability:
\[
P_{\mathrm{AMP}}(x) \in [0,1].
\]
The classifier’s held-out test ROC-AUC is 0.9701, with an F1 score of 0.9129. These values characterize its performance on the associated benchmark and do not guarantee the accuracy of predictions on generated sequences.
\item Predicted pMIC: A Random Forest regression model estimates predicted pMIC using the same 29 sequence-derived features. Its held-out test performance is \(R^{2}\)=0.3378 and MAE=0.4437, indicating moderate predictive accuracy.

Predicted pMIC is treated separately from the AMP activity probability. The two quantities represent different prediction tasks and are not interchangeable.
\item Hemolysis prediction: The hemolysis predictor combines ESM-2 representations with XGBoost regression. The implementation uses the ESM-2 t33-650M UR50D model, producing a 1,280-dimensional representation, together with a fixed log10 concentration input of $-1.0$.

The model estimates a hemolysis-related output:
\[
H(x) = f_{\mathrm{hem}}(x).
\]
Its held-out test performance is \(R^{2}\)=0.3877 and MAE=16.1913. The predictor’s raw regression output is not constrained to the physical range [0,100]. Therefore, values are treated as model outputs rather than interpreted directly as experimentally measured hemolysis percentages.
\item Physicochemical characterization: Generated candidates are additionally characterized using 12 physicochemical properties. These descriptors support the analysis of sequence composition and related molecular characteristics alongside the prediction scores.

The prediction models and physicochemical descriptors provide complementary computational evidence. Their outputs are used for candidate assessment and selection, not as substitutes for biological experiments.
\end{enumerate}

\subsection{Baseline-Relative Multi-Objective Candidate Prioritization}

Candidate prioritization was formulated as a three-objective decision
problem that maximizes predicted AMP activity and pMIC while minimizing
predicted hemolysis. For candidate $x$, the objective vector is
\[
\mathbf{f}(x)
=
\left[
P_{\mathrm{AMP}}(x),
P_{\mathrm{pMIC}}(x),
-H(x)
\right].
\]
For each selection call, eight generated candidates were evaluated, and
Pareto nondominance was used to identify candidates representing
different activity--potency--hemolysis trade-offs.

The distinguishing decision rule is a baseline-relative hemolysis
non-degradation criterion. For baseline candidate $x_0$, the eligible
Pareto set is defined as
\[
\mathcal{S}
=
\left\{
x\in\mathcal{P}: H(x)\leq H(x_0)
\right\}.
\]
When an eligible nondominated candidate exists, selection is restricted
to this set. If no eligible nondominated candidate exists, the
implemented Pareto fallback is retained. The final candidate is then
selected using the implemented normalized AMP-first lexicographic
ordering, followed by pMIC, predicted hemolysis, and candidate index as
the tie-breaker.

This formulation does not define an absolute hemolysis threshold and
does not represent experimental safety. It instead provides a local
computational rule for preventing an increase in predicted hemolysis
relative to the corresponding baseline during candidate prioritization. The complete procedure is
summarized in Algorithm~\ref{alg:baseline_hemolysis_selection}.

\begin{algorithm}[!t]
\caption{Baseline-Relative Multi-Objective Candidate Prioritization}
\label{alg:baseline_hemolysis_selection}
\begin{algorithmic}[1]

\REQUIRE Baseline latent proposal $\mathbf{z}_0$
\REQUIRE Candidate count $C=8$
\REQUIRE Transformer-VAE decoder $\mathcal{D}$
\REQUIRE AMP predictor $f_{\mathrm{AMP}}$, pMIC predictor $f_{\mathrm{pMIC}}$
\REQUIRE Hemolysis predictor $f_{\mathrm{H}}$

\STATE Set $\mathbf{z}_0$ as candidate 0 and decode
$x_0\leftarrow\mathcal{D}(\mathbf{z}_0)$
\STATE Generate $\mathbf{z}_i=\mathbf{z}_0+0.05\boldsymbol{\epsilon}_i$,
$\boldsymbol{\epsilon}_i\sim\mathcal{N}(\mathbf{0},\mathbf{I})$, $i=1,\ldots,C-1$
\STATE Decode candidates $x_i\leftarrow\mathcal{D}(\mathbf{z}_i)$ and apply
sequence-feasibility constraints
\STATE Retain feasible candidates $\mathcal{X}$

\FOR{each $x_i\in\mathcal{X}$}
    \STATE $a_i\leftarrow f_{\mathrm{AMP}}(x_i)$,\quad
    $p_i\leftarrow f_{\mathrm{pMIC}}(x_i)$,\quad
    $h_i\leftarrow f_{\mathrm{H}}(x_i)$
\ENDFOR

\STATE Construct $\mathbf{F}_i\leftarrow[a_i,\;p_i,\;-h_i]$ and identify
the nondominated set $\mathcal{P}$
\STATE If $x_0$ is feasible, evaluate $h_0\leftarrow f_{\mathrm{H}}(x_0)$ and
construct $\mathcal{S}\leftarrow\{x_i\in\mathcal{P}:h_i\leq h_0\}$
\IF{$x_0$ is feasible and $\mathcal{S}\neq\emptyset$}
    \STATE $\mathcal{Q}\leftarrow\mathcal{S}$
\ELSE
    \STATE $\mathcal{Q}\leftarrow\mathcal{P}$
\ENDIF

\STATE Normalize objective values within $\mathcal{Q}$ and select by
AMP-first lexicographic ordering:
\STATE \hspace{1em}
$\mathrm{AMP}\rightarrow\mathrm{pMIC}\rightarrow
-\mathrm{hemolysis}\rightarrow\mathrm{candidate\ index}$

\RETURN Selected peptide

\end{algorithmic}
\end{algorithm}

\section{Experimental Setup}
The evaluation was designed to assess the proposed framework at three levels: length-specific generative behavior, candidate-level prioritization, and population-level computational characteristics. Reconstruction metrics were used to assess the learned sequence representations, while the baseline-relative hemolysis criterion was evaluated across individual candidate-selection calls. Independently generated hemolysis-aware selected and unguided populations were subsequently compared using objective distributions, statistical testing, novelty analysis, and objective-space characterization. All biological properties reported in these analyses are predictor-derived computational estimates.

\subsection{Computational Environment and Software}
The computational experiments were implemented in Python using
PyTorch-based deep learning components for Transformer-VAE training and
latent diffusion, together with the corresponding scientific computing
and machine-learning libraries for preprocessing, prediction, and
evaluation. GPU acceleration and mixed-precision computation were used
where supported. The AMP activity and pMIC prediction models were
implemented using gradient-boosted and ensemble tree-based methods,
respectively, while the hemolysis predictor used ESM-2 representations
followed by XGBoost regression. All experiments used fixed random seeds
where specified in Section III to improve reproducibility.

\subsection{Generative Model Configuration}
Separate Transformer-VAE and latent diffusion models were trained for the
5--40 and 41--60 amino-acid regimes. The Transformer-VAE models used the
training, validation, and test partitions described in Section III-A, with the architecture and training configurations summarized in Table~\ref{tab:vae_configuration}.

The selected VAE checkpoints were used to construct the corresponding
latent spaces and train the branch-specific diffusion models. Generation
was performed independently for the two length regimes to avoid combining
their different sequence-length distributions.

\subsection{Candidate Generation and Prioritization Protocol}
The final hemolysis-aware selected population contained 1,000 unique generated sequences, with 500 candidates from each length regime. For each candidate-selection call, eight candidate sequences were evaluated using the frozen AMP, pMIC, and hemolysis predictors. Candidate prioritization used the three objectives defined in Section III-F, followed by Pareto filtering and the baseline-relative predicted-hemolysis non-degradation criterion. An independently generated 1,000-sequence unguided population, balanced across the same length regimes, was used for population-level comparison. Because the two populations were independently generated, they were treated as independent samples for statistical analysis.

\subsection{Evaluation Criteria}
Evaluation was organized around four questions. First, reconstruction metrics assessed whether the two length-specific VAE branches learned usable sequence representations. Second, candidate-level selection analysis assessed whether the baseline-relative hemolysis criterion operated as intended across the complete selection process. Third, population-level analyses compared the hemolysis-aware selected and independently generated unguided populations using objective distributions, Mann–Whitney U tests, Holm correction, bootstrap confidence intervals, and Cliff’s \(\delta\). Fourth, novelty, embedding-space, objective-space, and model-associated attribution analyses characterized the resulting candidate population. SHAP values were interpreted as model-associated attribution rather than causal biological effects. No wet-laboratory experiments were performed.

\section{Results and Discussion}
\subsection{Validation of the Length-Specific Generative Models}
Before latent diffusion and candidate generation, the reconstruction behavior of the two length-specific Transformer-VAE branches was evaluated using held-out sequences. The results are summarized in Table \ref{tab:vae_configuration}. The short-peptide branch achieved a token-level reconstruction accuracy of 0.7451, an exact sequence reconstruction rate of 0.1463, and a perplexity of 2.3529. The long-peptide branch achieved a token accuracy of 0.5294, an exact sequence reconstruction rate of 0.0147, and a perplexity of 4.3766.

The results show that reconstruction fidelity is much lower for the 41–60-residue regime. This difference needs to be understood in light of the dataset composition. The short branch has 12,631 training sequences while the long branch has 543. That means the long branch has 23 times fewer training examples. Because of this the long branch offers less sequence diversity for the model to learn from. The lower reconstruction fidelity in the branch could be due to the increased sequence complexity that comes with longer sequences, as well as the smaller number of training examples available, for that regime.

Consequently differences in the generated distributions between the two branches should not be attributed solely to peptide length. These differences may also reflect differences in the amount of sequence diversity represented in the training populations. This consideration is important when interpreting the branch-level activity, potency, and hemolysis predictions reported below.
\begin{figure}[!t]
    \centering
\includegraphics[width=\columnwidth]{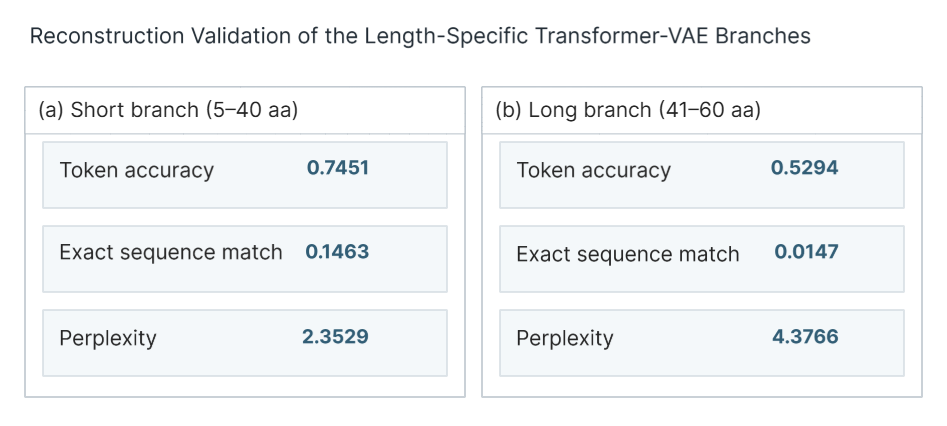}
    \caption{Reconstruction validation of the length-specific Transformer-VAE branches. The short branch (5--40 aa) achieves a token accuracy of 0.7451, an exact sequence match of 0.1463, and a perplexity of 2.3529, whereas the long branch (41--60 aa) achieves 0.5294, 0.0147, and 4.3766, respectively.}
    \label{fig:vae_validation}
\end{figure}

These results provide evidence that both branches learned non-trivial sequence representations while identifying lower reconstruction fidelity as an important limitation of the long branch. Fig.~\ref{fig:vae_validation} summarizes the reconstruction metrics for the two length-specific branches.

\subsection{Generated Candidate Population}
The proposed framework created a set of 1,000 unique peptide sequences, comprising 500 short peptides (5–40 amino acids) and 500 long peptides (41–60 amino acids). The two branches produced predicted objective profiles. These differences reflect the sequence-length regimes rather than a single uniform population.

For the short-peptide branch, the mean predicted AMP probability was 0.859, the mean predicted pMIC was 4.931, and the mean predicted hemolysis score was 3.290. For the long-peptide branch, the corresponding means were 0.548, 5.390, and 10.271. These values indicate that the branches occupy different regions of the model-predicted activity–potency–hemolysis space. They should not be interpreted as measured antimicrobial activity, MIC, or hemolysis.

\begin{figure*}[!t]
    \centering
    \includegraphics[width=0.95\textwidth]{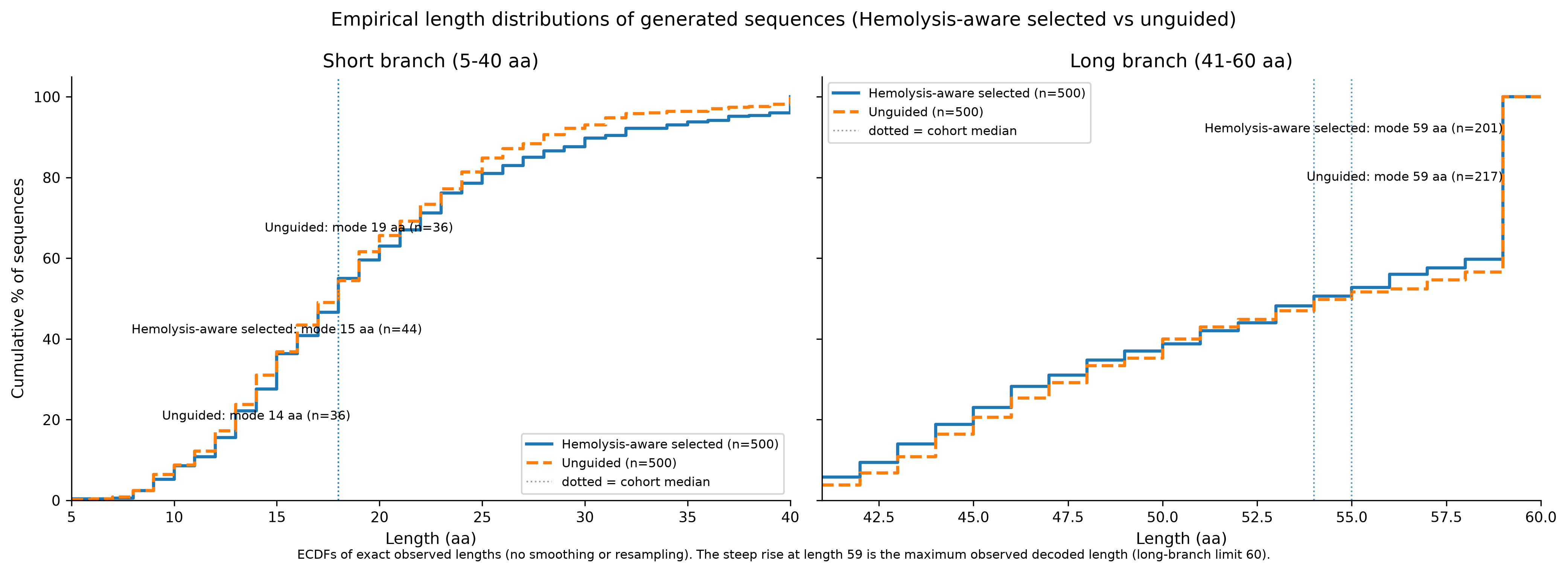}
    \caption{Empirical sequence-length distributions of the generated short- and long-peptide populations. The generated candidates remain within their respective modeling regimes of 5–40 and 41–60 amino acids.}
    \label{fig:length}
\end{figure*}

\begin{figure*}[!t]
    \centering    \includegraphics[width=0.95\textwidth]{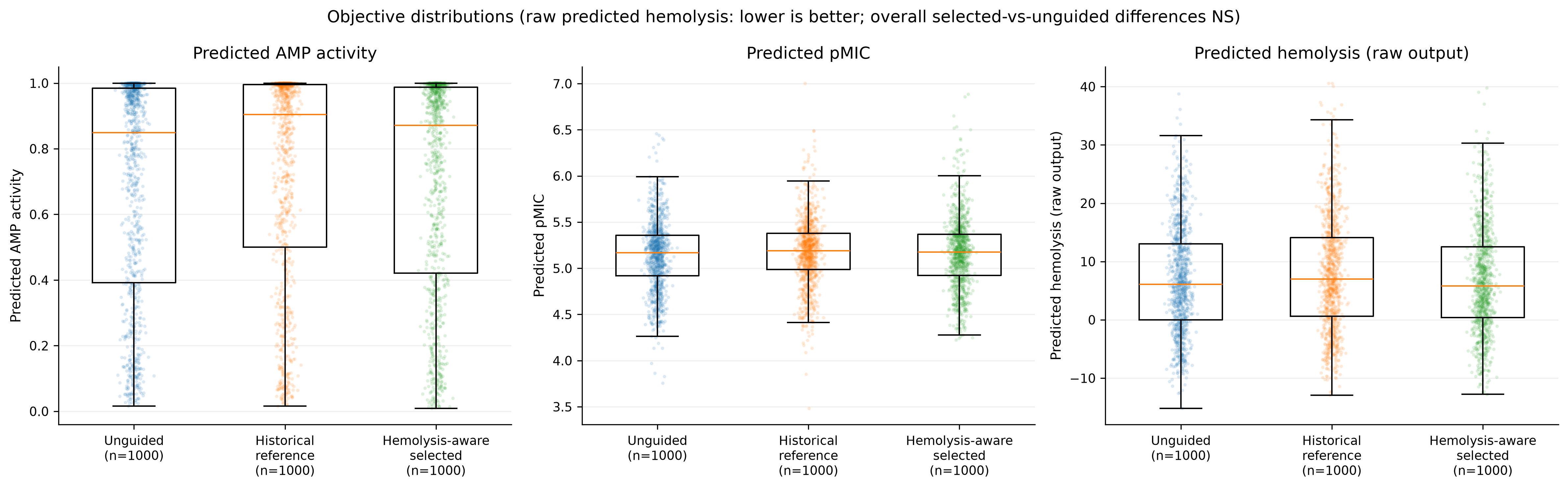}
    \caption{Objective distributions for unguided, historical reference, and hemolysis-aware selected peptide populations. The distributions show predicted AMP activity, predicted pMIC, and raw predicted hemolysis across the evaluated populations. Lower predicted hemolysis outputs indicate lower values according to the computational predictor and should not be interpreted as experimentally measured hemolysis percentages.}
    \label{fig:objective}
\end{figure*}

The length distributions also remained within the intended ranges. Short peptides had a mean length of 19.56 residues, while long peptides had a mean length of 52.48 residues. The branch-specific distributions are shown in Fig.~\ref{fig:length} , and the objective distributions are summarized in Fig.~\ref{fig:objective}. The generated population therefore demonstrates computational generation across both specified length regimes, while the differing objective profiles highlight the need to evaluate each branch separately.

\subsection{Validation of Baseline-Relative Candidate Prioritization}
The baseline-relative predicted-hemolysis constraint was evaluated over 9,000 candidate-selection calls during the full generation run. The constraint was active in 6,168 calls (68.53\%). Across all calls, the selected candidate had predicted hemolysis no greater than that of its corresponding baseline: 5,802 selections (64.47\%) had lower predicted hemolysis and 3,198 (35.53\%) had equal predicted hemolysis, with no observed selection exceeding its baseline.

\begin{figure*}[t]
    \centering
    \includegraphics[width=\textwidth]{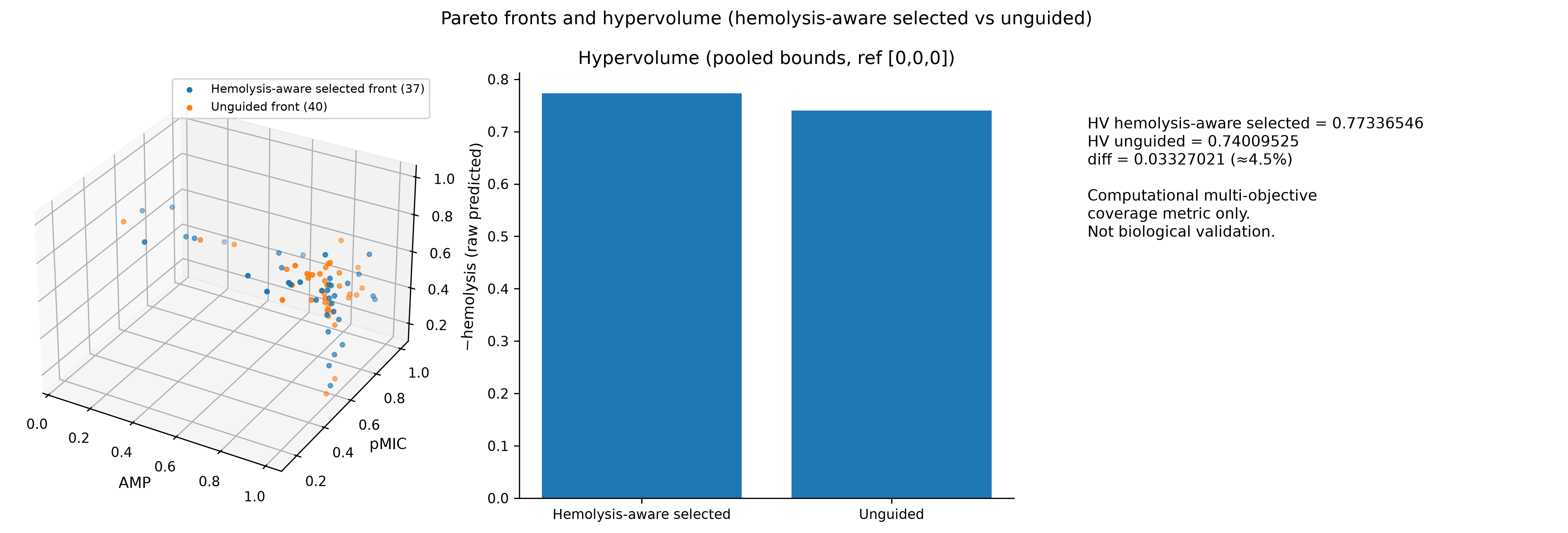}
    \caption{Pareto-front and hypervolume analysis comparing the hemolysis-constrained
    and unguided generated populations. The three objectives are predicted
    AMP activity, predicted pMIC, and negative predicted hemolysis. Hypervolume
    values are computed using pooled bounds and the reference point
    $\mathbf{r}=[0,0,0]$. The analysis represents computational multi-objective coverage of the objective space and does not constitute biological validation.}
    \label{fig:pareto}
\end{figure*}

These results demonstrate that the implemented candidate-prioritization rule operated as intended at the individual selection-call level. Importantly, this result represents local non-degradation relative to each baseline, rather than an absolute hemolysis threshold or evidence that the selected population is biologically non-hemolytic.
Pareto-front and hypervolume analysis provided a complementary population-level view of the three-objective space. The Pareto fronts and
corresponding hypervolume values for the hemolysis-constrained and unguided
populations are shown in Fig.~\ref{fig:pareto}.
The hemolysis-aware selected population had a hypervolume of 0.7734 compared with 0.7401 for the independently generated unguided population, an absolute difference of 0.0333 (approximately 4.5\%). This indicates greater computational objective-space coverage under the specified normalization and reference point, but the difference should be interpreted descriptively because the comparison represents one generated population per condition.

\subsection{Comparison With Unguided Generation}
The hemolysis-constrained population was compared with an independently generated unguided population of 1,000 unique sequences, balanced across the two length regimes. Mean AMP probability, predicted pMIC, and predicted hemolysis were 0.704, 5.161, and 6.781 for the constrained population, compared with 0.689, 5.134, and 6.846 for the unguided population, giving differences of $+0.0149$, $+0.0261$, and $-0.0658$, respectively. Table~\ref{tab:statistical_robustness} summarizes these differences with multiple-comparison-adjusted significance tests and effect sizes.
Overall AMP probability differed after Holm correction ($p_{\mathrm{adj}}=0.000707$), but the effect was negligible (Cliff's $\delta=0.0249$). Overall pMIC and predicted hemolysis were not significant after correction ($p_{\mathrm{adj}}=0.05998$ and 0.10469). Short-peptide AMP probability and pMIC were also statistically detectable, but with negligible effects ($\delta=0.0455$ and 0.0529); no long-peptide comparison was significant. Thus, the results do not demonstrate broad population-level improvement.

These results address a different question from the candidate-level constraint. The constraint checks whether each selected candidate has a predicted hemolysis value no higher than its corresponding baseline. The population comparison, by contrast, examines differences between the selected and unguided populations. Since these populations were generated independently, the observed differences cannot be attributed to the prioritization rule alone or taken as evidence that it consistently improves the overall population.

\begin{table*}[!t]
\caption{STATISTICAL COMPARISON OF SELECTED AND UNGUIDED AMP POPULATIONS ACROSS ACTIVITY, pMIC, AND PREDICTED HEMOLYSIS}
\label{tab:statistical_robustness}
\centering
\fontsize{10}{11.5}\selectfont
\setlength{\tabcolsep}{8pt}
\renewcommand{\arraystretch}{1.15}
\begin{tabular}{@{}llrrrrrr@{}}
\toprule
\textbf{Scope} &
\textbf{Metric} &
\textbf{$n$} &
\textbf{Selected Mean} &
\textbf{Unguided Mean} &
\textbf{Mean Diff.} &
\textbf{Holm-$p$} &
\textbf{Cliff's $\delta$} \\
\midrule

Overall & AMP activity
& 1000 & 0.7036 & 0.6887 & +0.0149 & 0.000707 & +0.0249 \\

Overall & pMIC
& 1000 & 5.1606 & 5.1345 & +0.0261 & 0.059976 & +0.0265 \\

Overall & Predicted hemolysis
& 1000 & 6.7806 & 6.8464 & -0.0658 & 0.104685 & -0.0050 \\

\midrule

Short & AMP activity
& 500 & 0.8593 & 0.8298 & +0.0295 & $<0.000001$ & +0.0455 \\

Short & pMIC
& 500 & 4.9307 & 4.8977 & +0.0331 & 0.000041 & +0.0529 \\

Short & Predicted hemolysis
& 500 & 3.2899 & 2.7940 & +0.4959 & 0.059976 & +0.0419 \\

\midrule

Long & AMP activity
& 500 & 0.5480 & 0.5477 & +0.0003 & 1.000000 & -0.0018 \\

Long & pMIC
& 500 & 5.3904 & 5.3713 & +0.0191 & 1.000000 & +0.0199 \\

Long & Predicted hemolysis
& 500 & 10.2713 & 10.8987 & -0.6275 & 1.000000 & -0.0584 \\

\bottomrule
\end{tabular}

\vspace{2pt}
\begin{minipage}{0.96\textwidth}
\footnotesize
\textit{Notes:} Holm-adjusted $p$-values are reported for nine
pre-specified comparisons. Mean Diff.\ is calculated as selected
mean minus unguided mean. Cliff's $\delta$ quantifies the direction
and magnitude of the distributional difference. Predicted hemolysis
values are raw model outputs and should not be interpreted as
experimentally measured hemolysis percentages or direct evidence
of biological safety.
\end{minipage}
\end{table*}

\subsection{Novelty and Sequence-Space Analysis}

Novelty was evaluated against the frozen training, held-out, and external reference sets. No exact sequence matches were found in any of these sets.

The similarity analysis identified three generated sequences as closely related to known peptides under the defined external similarity criteria. Another 16 sequences were flagged for review, and these groups may overlap. These findings show that exact sequence matching alone cannot establish novelty, since peptides with different amino acid sequences may still share substantial similarity with known peptides. The novelty results should therefore be interpreted in the context of the reference databases, alignment thresholds, and embedding methods used in the analysis.

The UMAP visualization shows overlap between generated candidates and regions occupied by reference AMP embeddings\cite{mcinnes2018umap}. 
\begin{figure*}[t]
    \centering
    \includegraphics[width=\textwidth]{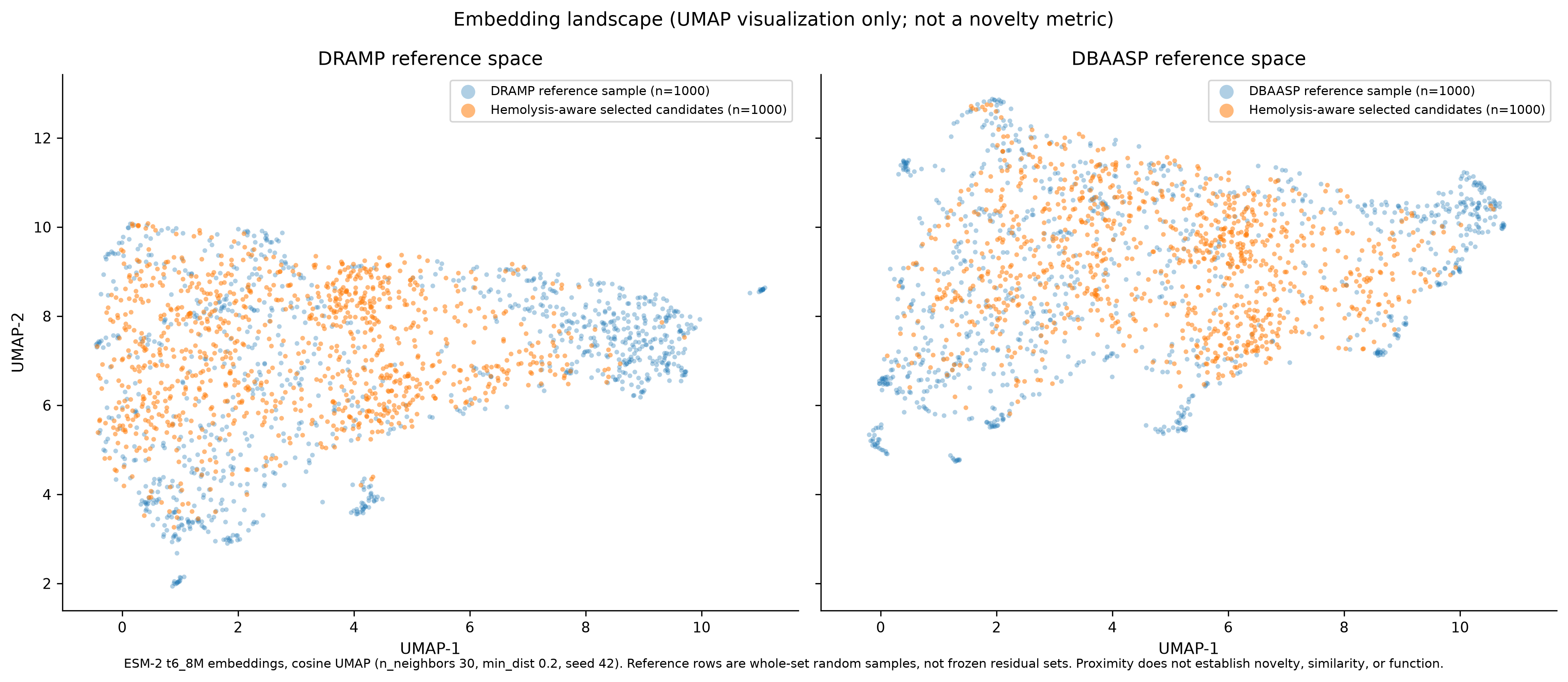}
    \caption{Embedding-space visualization of hemolysis-aware selected candidates and randomly sampled reference peptides from DRAMP and DBAASP using ESM-2 embeddings. UMAP is used for visualization of embedding-space distribution only; proximity in the embedding space does not establish sequence novelty, biological similarity, functional equivalence, or biological plausibility.}
    \label{fig:umap}
\end{figure*}
This provides a visual comparison of embedding-space distribution, but it is not proof of biological plausibility, function, or novelty. Fig.~\ref{fig:umap} and Table~\ref{tab:novelty_analysis} summarize the computational novelty and embedding analyses.
\subsection{Explainability and Objective Relationships}

\begin{table}[!t]
\caption{NOVELTY ANALYSIS OF GENERATED PEPTIDES}
\label{tab:novelty_analysis}
\centering
\fontsize{10}{11.5}\selectfont
\setlength{\tabcolsep}{4pt}
\renewcommand{\arraystretch}{1.15}

\begin{tabular}{@{}p{7cm}r@{}}
\toprule
\textbf{Novelty Metric} & \textbf{Value} \\
\midrule
Exact matches & 0/1000 \\
ESM-DRAMP mean cosine similarity & 0.9659 \\
ESM-DBAASP mean cosine similarity & 0.9409 \\
Internal nearest-neighbor identity mean & 0.3828 \\
Review-flagged & 16 \\
\bottomrule
\end{tabular}
\end{table}

SHAP analysis was used to examine which input features were associated with the predictions of the activity\cite{lundberg2017unified}, pMIC, and hemolysis models. For AMP classification, net-charge proxy, cysteine fraction, tryptophan fraction, lysine fraction, and arginine fraction were among the leading features by mean absolute SHAP value. For pMIC prediction, molecular weight and peptide length were prominent, followed by net charge and anionic fraction.

The hemolysis model’s leading attributions were ESM-2 embedding coordinates. These dimensions are not directly interpretable as individual biochemical mechanisms, so their importance should not be translated into mechanistic claims. More generally, SHAP describes model-associated attribution under the chosen background data; it does not establish causality or show that changing a feature would produce a corresponding biological effect.

The generated population also showed a positive association between predicted pMIC and predicted hemolysis (Spearman correlation approximately 0.504). This association suggests a potential trade-off within the generated sample, but it should not be generalized as a universal biochemical relationship. 

\subsection{Discussion}
The results suggest that the proposed AMP design framework works through three main stages: generating peptides in separate length groups, evaluating them with property predictors, and prioritizing candidates against a defined baseline. Keeping these stages separate helps distinguish the quality of the generated sequences from their predicted properties and the rules used to select them.

The reconstruction results differed between the two generative branches. The short-peptide branch reproduced sequences more accurately than the long-peptide branch. This difference is consistent with the larger training set available for short peptides. The long-peptide branch appears to be more limited by the available data, so the differences between the generated populations cannot be attributed to peptide length alone.

The baseline-relative selection rule was consistent with its intended purpose. Across 9,000 selection calls, none of the selected candidates had a predicted hemolysis value above its corresponding baseline. This result confirms that the implemented procedure maintained the specified hemolysis constraint during candidate selection. It does not, by itself, show that the selected population has lower hemolysis overall. The two analyses address different questions: the selection rule compares each candidate with its own baseline, while the population analysis compares the distributions of selected and unguided candidates.

The population-level results were more limited. Overall AMP probability differed significantly after Holm correction yet the effect size was negligible. Overall pMIC and predicted hemolysis did not show significant differences after correction. Some comparisons within the short-peptide group reached significance yet their effect sizes were also negligible. These findings do not establish an improvement, across all the evaluated objectives. The selected population also covered a hypervolume in the normalized objective space under the chosen reference point. This indicates coverage according to that particular computational measure yet the comparison remains descriptive because only one generated population was evaluated under each condition.

When we look at AMP‑generation methods the main contribution of this framework is how it organizes the design process. The framework uses branches for different peptide lengths. The framework runs a shared predictor‑based evaluation stage. The framework ranks AMP candidates by using a multi‑objective rule. This structure allows the selection process to be studied separately from the strength of the models.

Taken together the findings support using the framework, for AMP candidate prioritization. The findings do not prove that the generated peptides have activity or are biologically safe. Independent‑seed evaluations and laboratory experiments are still needed. These steps are required to see whether the computational patterns show up as results.

\section{Limitations}

There are several limitations to the interpretation of the results. First, all generated candidates were screened against frozen predictive models, not against experimental measurements. The AMP predictor performed well on held-out data, while the pMIC and haemolysis models were more modest, and so their results should be interpreted as in silico estimates, not measured biological properties. The haemolysis model also yields unconstrained raw regression outputs which are not to be interpreted as experimental percentages outside the physical range.

Second, the VAE datasets were randomly split after exact sequence deduplication, without explicit homology control across splits. Therefore, related sequences may appear across partitions, thereby weakening the reported generalisation estimates. The training set of long-peptides is substantially smaller and also limits the reconstruction fidelity and the latent-space coverage for that branch.

Third the comparison at the population level shows one run per condition. Therefore does not show differences between seeds. Checking each seed separately is needed to see if the differences seen at the population level are real. Work, in the future should also include splitting that takes into account similarities making sure the predictors are correct estimating uncertainty and checking how well the sequences perform when they are not part of the data.

Fourth novelty is measured based on the reference collections and similarity rules used in this study. Finding zero matches shows the sequences are not identical but it doesn’t prove they are biologically or functionally new. Finally we still need to test the activity, MIC, hemolysis and other important traits in real experiments before we can say anything, about their biological use or possible treatment value.

\section{Conclusion}

This study presented an integrated computational framework for AMP generation and multi-objective candidate prioritization across two length-specific regimes. Separate Transformer-VAE and latent diffusion branches were used for short (5–40 aa) and longer (41–60 aa) peptides, followed by a common predictor-based evaluation stage covering AMP activity, pMIC, predicted hemolysis, sequence novelty, and physicochemical characteristics.

A central methodological component is the incorporation of a baseline-relative predicted-hemolysis non-degradation criterion into Pareto-based candidate prioritization. Across the evaluated selection process, the selected candidate did not exceed its corresponding baseline in predicted hemolysis, demonstrating the intended local behavior of the implemented decision rule. This local result should be distinguished from population-level comparison with independently generated unguided candidates.

The population-level analysis demonstrated statistically detectable differences for some AMP-related comparisons; however, the corresponding effect sizes were negligible and the analysis did not demonstrate consistent improvement across AMP activity, pMIC, and predicted haemolysis. Therefore, the framework should be viewed primarily as a computational approach to narrow and prioritise AMP sequence space rather than as evidence for universal optimisation superiority.

The 1,000 resulting unique sequences were further analysed for novelty, embedding-space, physicochemical, objective-space, and model-associated attribution. These analyses offer orthogonal computational evidence but do not show biological activity, safety or functional novelty.

Future work should include independent-seed evaluation, homology-aware evaluation, predictor calibration and uncertainty estimation, explicit out-of-distribution analysis, wider novelty assessment, and experimental validation of computationally prioritised candidates.
\bibliographystyle{IEEEtran}
\bibliography{references}
\end{document}